\documentclass[aps,prd,reprint,amsmath,amssymb,superscriptaddress,floatfix,longbibliography,nofootinbib]{revtex4-2}
\usepackage[T1]{fontenc}
\usepackage{graphicx}
\usepackage{booktabs}
\newcommand{\tworowcell}[1]{\raisebox{-.5\normalbaselineskip}[0pt][0pt]{#1}}
\usepackage{needspace}
\usepackage[colorlinks=true,linkcolor=blue,citecolor=blue,urlcolor=blue]{hyperref}
\newcommand{\eV}{\,\mathrm{eV}}
\newcommand{\GeV}{\,\mathrm{GeV}}

\begin{document}

\title{Complementary Axion Constraints from Neutron-Star and Mixed-Binary Inspirals}
\author{Chen-hao Xie}
\affiliation{School of Physics, Dalian University of Technology, Dalian 116024, China}
\author{Bai-rong Zhang}
\affiliation{International Centre for Theoretical Physics Asia-Pacific, University of Chinese Academy of Sciences, 100190 Beijing, China}
\author{Jun Zhang}
\affiliation{International Centre for Theoretical Physics Asia-Pacific, University of Chinese Academy of Sciences, 100190 Beijing, China}
\affiliation{Taiji Laboratory for Gravitational Wave Universe (Beijing/Hangzhou), University of Chinese Academy of Sciences, 100049 Beijing, China}
\author{Hai-tian Wang}
\email{wanght9@dlut.edu.cn}
\affiliation{School of Physics, Dalian University of Technology, Dalian 116024, China}

\begin{abstract}
Dense nuclear matter can endow neutron stars with axion charge, modifying compact-binary inspirals through an additional force and dipole radiation. We jointly analyze five gravitational-wave events to constrain light axions with nuclear couplings similar to those of the quantum chromodynamics axion. Binary neutron stars and neutron star-black hole systems probe complementary axion mass ranges, set by the force range and the radiation threshold. At an axion mass of $10^{-14}\eV$, the one-sided $3\sigma$ upper limit on the decay constant is $4.83\times10^{15}\GeV$, or $3.77\times10^{15}\GeV$ if GW190425 is interpreted as a neutron star-black hole system. Within the adopted stellar-charge model, these bounds connect the gravitational-wave and white dwarf exclusions at low masses without requiring axions to constitute dark matter or to couple appreciably to photons. The results demonstrate that combining different compact-binary populations extends gravitational-wave searches for nuclear-coupled axions.
\end{abstract}
\maketitle

\section{Introduction}
Axions and axionlike particles (ALPs) are light pseudoscalar particles that generally arise in fundamental theories beyond the Standard Model with motivations ranging from the strong-$CP$ problem~\cite{Peccei:1977ur} to string compactifications~\cite{Svrcek:2006yi,Arvanitaki:2009fg}. While ALPs have been extensively searched for in laboratory experiments~\cite{ADMX:2018prl,ALPS:2025results} and through their astrophysical and cosmological signatures~\cite{Springmann:2024ret,Balkin:2022qer,Blum:2014vsa,Gomez-Banon:2024oux,KumarPoddar:2019jxe,Poddar:2023pfj}, the detection of gravitational waves (GWs) offers a different route of probing ALPs given their behavior in the extreme gravitational environment. In particular, for light ALPs with quantum chromodynamics (QCD)-like nuclear couplings and a suppressed vacuum potential~\cite{DiLuzio:2021pxd}, dense matter can favor a nonzero axion field inside a neutron star~\cite{Kumamoto:2024wjd}, endowing it with macroscopic charge~\cite{Hook:2017psm}. During inspiral, the ALPs mediate an additional force between neutron stars and produce dipole radiation that alter the orbital evolution and produce an accumulated GW phase shift~\cite{Huang:2018pbu,Roy:2025qaa}. The binary neutron star (BNS) event GW170817~\cite{LIGOScientific:2017vwq} provided the first GW constraints on the nuclear coupling of such particles~\cite{Zhang:2021mks}, even without an ambient axion dark matter population.

Since the detection of GW170817, detector upgrades have improved the sensitivity of the LIGO-Virgo-KAGRA (LVK) network, while the O3 and O4 observing runs have expanded the compact-binary catalog from 11 events in GWTC-1 to 390 candidates in GWTC-5.0~\cite{LIGOScientific:2018mvr,KAGRA:2021vkt,LIGOScientific:2026wfs}. GW190425 was reported as a second BNS candidate~\cite{LIGOScientific:2020aai};\footnote{However, an NSBH interpretation of GW190425 also remains possible~\cite{Han:2020qmn,Kyutoku:2020xka,Essick:2020ghc}.} the first observed neutron star-black hole (NSBH) mergers~\cite{LIGOScientific:2021qlt} and later NSBH candidates~\cite{LIGOScientific:2025slb,LIGOScientific:2024elc} extend the sample to a different binary population. In terms of probing ALPs, BNSs and NSBHs provide complementary probes of ALPs across different ranges of the axion mass $m_a$: The axion force has a range of $1/m_a$, whereas dipole emission requires the orbital angular frequency to exceed $m_a$. A BNS can therefore probe axion masses for which dipole radiation is kinematically forbidden throughout the observed band, where an NSBH carries no intrinsic axion-induced phase information. At low axion masses, however, the long-range force can mimic a shift in chirp mass~\cite{Zhang:2021mks}, while similar charge-to-mass ratios suppress dipole radiation in BNSs. In contrast, the absence of dipole cancellation in NSBHs allows dipole radiation to provide an independent constraint on $f_a$, helping to lift this degeneracy.

\begin{figure}[!t]
    \centering
    \includegraphics[width=\columnwidth]{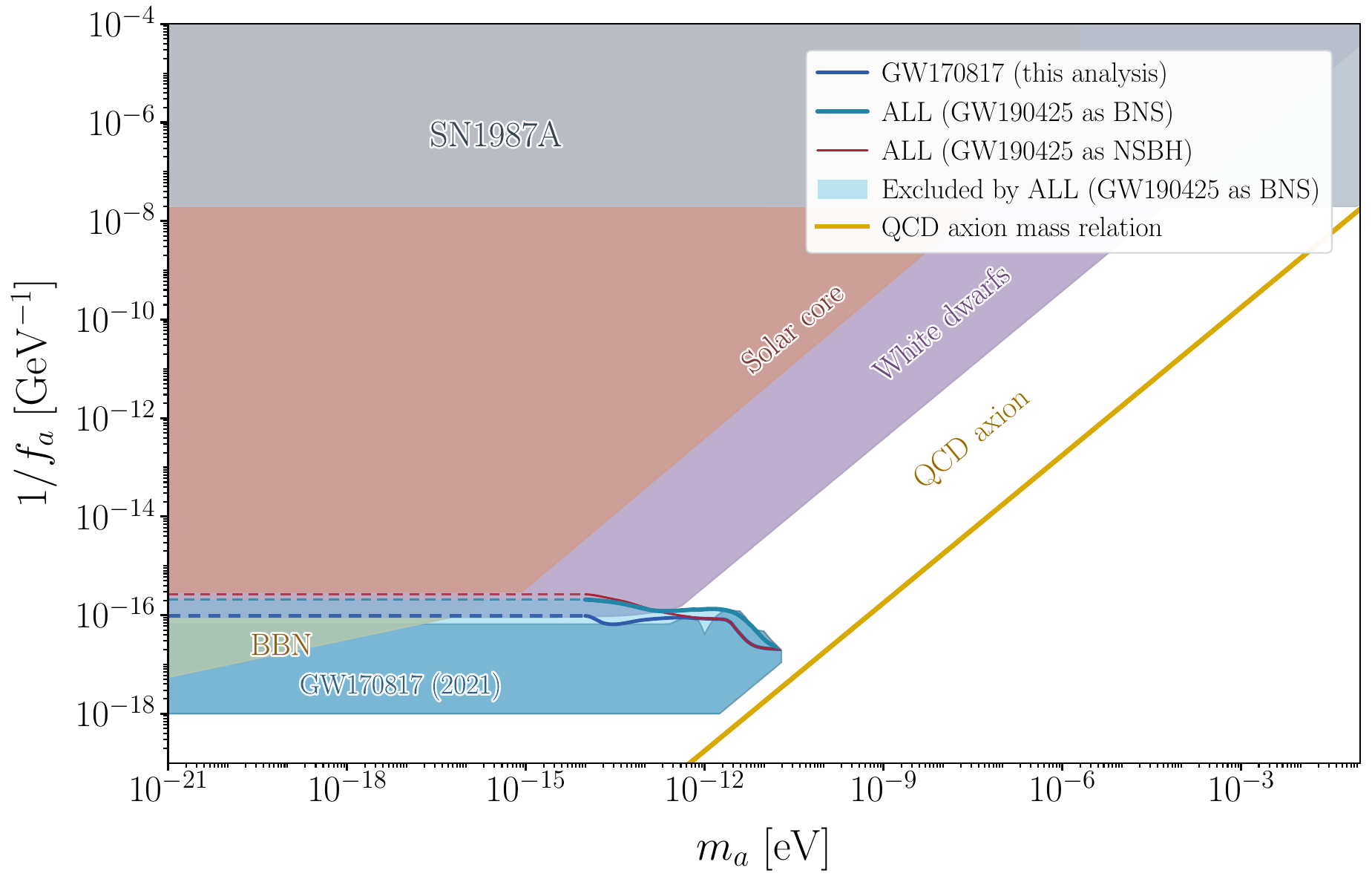}
    \caption{
        Axion constraints in the $(m_a,1/f_a)$ plane. Our GW curves show $1/f_a^{\mathrm{UL}}$ for GW170817 alone (blue) and for all five events with GW190425 treated as a BNS (thick teal) or an NSBH (thin dark red). Here $f_a^{\mathrm{UL}}$ is the one-sided $3\sigma$ credible upper limit at fixed $m_a$, assuming $Q_1Q_2>0$ for BNSs. Dashed segments denote constant extrapolations below $m_a=10^{-14}\,\mathrm{eV}$. Shading below the teal curve shows the region excluded for the BNS interpretation of GW190425. At low $m_a$, we extrapolate this region to $f_a\sim10^{18}\,\mathrm{GeV}$, the largest decay constant for which a typical neutron star can source a macroscopic axion field~\cite{Hook:2017psm,Huang:2018pbu,Zhang:2021mks}. In this regime, both joint bounds close the gap in $f_a$ between the published GW170817 and white dwarf exclusions~\cite{Balkin:2022qer,Zhang:2021mks}. Other shading denotes SN1987A, solar, and big bang nucleosynthesis (BBN) bounds~\cite{Blum:2014vsa,Hook:2017psm,DiLuzio:2021pxd,DiLuzio:2021gos,Springmann:2024ret}. Unlike the pulsar bounds of Ref.~\cite{Witte:2025ilt} (not shown), our GW bounds do not require an appreciable axion-photon coupling. The gold line shows the QCD axion mass relation~\cite{GrillidiCortona:2015jxo}.
        }
    \label{fig:exclusion}
\end{figure}

In this work, we analyze both BNS events GW170817, GW190425 and NSBH events GW200115, GW230518, and GW230529 to utilize this complementarity in probing ALPs. Observationally, GW170817 had a network signal-to-noise ratio (SNR) of 32.4 and a signal lasting approximately $100\,\mathrm{s}$ in band~\cite{LIGOScientific:2017vwq}, whereas GW200115, for example, had an SNR of 11.6~\cite{LIGOScientific:2021qlt}; the generally larger chirp masses of NSBHs also shorten their in-band inspirals at a fixed low-frequency cutoff. Fewer well-measured cycles can limit sensitivity to an accumulated phase shift~\cite{Sampson:2014qqa}, partly offsetting the NSBH dipole advantage. To make effective use of the LVK data, we analyze these events with source-appropriate inspiral waveforms and event-specific noise and calibration information. We also combine the single-event posteriors for shared axion parameters after removing the repeated prior, using boundary-corrected kernel density estimates (KDE) on a common logarithmic grid~\cite{Zimmerman:2019wzo,Lewis:2019xzd}. This joint treatment pools weak information across the complementary mass ranges without counting the shared prior multiple times. GW190425 is treated separately under BNS and NSBH hypotheses. Within the adopted stellar-charge model, the resulting low-mass bounds connect the GW and white-dwarf exclusions (Fig.~\ref{fig:exclusion}). The remainder of this paper presents the physical model, joint inference, population-dependent constraints, and their implications; waveform derivations appear in the \hyperref[app:axion]{Appendix}. We work with the units of $\hbar=c=1$.

\section{Physical model}
We consider ALPs with QCD-like nuclear couplings at a given decay constant $f_a$~\cite{DiLuzio:2021pxd}. Their low-energy vacuum potential is~\cite{Hook:2017psm,Huang:2018pbu}
\begin{equation}
V_{\rm vac}(a)=-\epsilon m_\pi^2 f_\pi^2
\sqrt{1-\frac{4m_um_d}{(m_u+m_d)^2}
\sin^2\left(\frac{a}{2f_a}\right)},
\label{eq:vacuum}
\end{equation}
where $m_\pi$, $f_\pi$, and $m_{u,d}$ are the pion mass, pion decay constant, and light-quark masses. For $\epsilon<0.1$, the vacuum axion mass is suppressed relative to that of a QCD axion at the same $f_a$. In nuclear matter with $m_u\simeq m_d$, the leading finite-density potential becomes
\begin{equation}
\begin{split}
V_{\rm dense}(a)=-m_\pi^2 f_\pi^2\bigg[
&\left(\epsilon-\frac{\sigma_N n_N}{m_\pi^2 f_\pi^2}\right)
\left|\cos\left(\frac{a}{2f_a}\right)\right|\\
&+\mathcal O\left(\left[\frac{\sigma_N n_N}{m_\pi^2 f_\pi^2}\right]^2\right)
\bigg],
\end{split}
\label{eq:dense}
\end{equation}
where $n_N$ is the nucleon number density and $\sigma_N\simeq59\,\mathrm{MeV}$~\cite{Alarcon:2011zs}. When $\sigma_Nn_N/(m_\pi^2 f_\pi^2)>\epsilon$, the $a=0$ solution is destabilized, leading to a macroscopic field. 

\begin{table}[tb]
\caption{Reported SNRs and inspiral cutoffs $f_{\max}$ for the five events. The last column gives the tightest one-sided $3\sigma$ credible upper limit on $f_a$ over the sampled range of $m_a$.}
\label{tab:event_limits}
\begin{ruledtabular}
\begin{tabular}{ccccc}
Event & Type & SNR & $f_{\max}$ (Hz) & $f_a^{\mathrm{UL}}$ ($10^{15}\,\mathrm{GeV}$) \\
\hline
GW170817 & BNS  & 32.4 & 1324            & 10.3 \\
\hline
\tworowcell{GW190425} & BNS  & \tworowcell{12.9} & \tworowcell{1075} & 14.5 \\
\cline{2-2}\cline{5-5}
         & NSBH &      &                 & \phantom{0}5.5 \\
\hline
GW200115 & NSBH & 11.6 & \phantom{0}468  & 17.7 \\
\hline
GW230518 & NSBH & 13.7 & \phantom{0}362  & 13.5 \\
\hline
GW230529 & NSBH & 11.8 & \phantom{0}689 & \phantom{0}6.9 \\
\end{tabular}
\end{ruledtabular}
\end{table}

The leading profile is $a\simeq\pm\pi f_a$ inside the star and $a\simeq\pm\pi f_a R_{\rm NS}e^{-m_a r}/r$ outside, which gives the leading stellar charge and binary interaction
\begin{equation}
Q_i=\pm4\pi^2 f_a R_i,\qquad
V_a(r)=-\frac{Q_1Q_2}{4\pi r}e^{-m_a r},
\label{eq:chargeforce}
\end{equation}
with $R_{\rm NS}$ and $R_i$ being the stellar radius. The macroscopic field requires that the potential-energy gain overcome its gradient energy, when~\cite{Hook:2017psm,Huang:2018pbu}
\begin{equation}
R_{\rm NS}\gtrsim m_T^{-1},\qquad
m_T=\frac{m_\pi f_\pi}{2f_a}
\sqrt{\frac{\sigma_N n_N}{m_\pi^2 f_\pi^2}-\epsilon}.
\label{eq:sourcing}
\end{equation}
The charge given by Eq.~(\ref{eq:chargeforce}) applies only where Eq.~(\ref{eq:sourcing}) holds.

%

For a circular binary with masses $M_1$ and $M_2$ and orbital angular frequency $\Omega$, dipole radiation carries power
\begin{equation}
P_a=\frac{(Q_1M_2-Q_2M_1)^2}{12\pi M^2}r^2\Omega^4
\left(1-\frac{m_a^2}{\Omega^2}\right)^{3/2}
\Theta(\Omega-m_a),
\label{eq:power}
\end{equation}
where $M=M_1+M_2$ and the power is zero for $\Omega\leq m_a$. Nearly equal charge-to-mass ratios suppress this channel in a BNS, whereas the uncharged black hole avoids this cancellation in an NSBH. For the dominant GW harmonic, $f=\Omega/\pi$, and the threshold is
\begin{equation}
f_{\rm th}=\frac{m_a}{\pi}
\simeq484\,\mathrm{Hz}\left(\frac{m_a}{10^{-12}\eV}\right).
\label{eq:threshold}
\end{equation}

The separation $r$ and the orbital frequency $\Omega$ define two distinct mass scales. Since the relative orbital speed $v=\Omega r$ is less than unity, there is a window $\Omega<m_a\lesssim 1/r$ in which the force can act across the binary but dipole emission is forbidden. In this window only a BNS carries an intrinsic axion phase shift in our model.

To model GWs from binaries involving charged neutron stars, we infer $R_i=GM_i/C_i$ from the compactness-tidal-deformability relation $C_i=C(\Lambda_i)$~\cite{Maselli:2013mva}, and add the leading axion phase to the general-relativistic (GR) waveform~\cite{Huang:2018pbu,Zhang:2021mks}. We use IMRPhenomXP\_NRTidalv3 for BNSs~\cite{Pratten:2020ceb,Abac:2023ujg} and IMRPhenomNSBH for NSBHs~\cite{Thompson:2020nei}. For BNSs, we perform separate analyses for the two signs of $Q_1Q_2$ and report the more conservative bounds obtained in the attractive case ($Q_1Q_2>0$). Induced charges and higher-order axion corrections are neglected.

\begin{figure*}[!t]
    \centering
    \includegraphics[width=\textwidth]{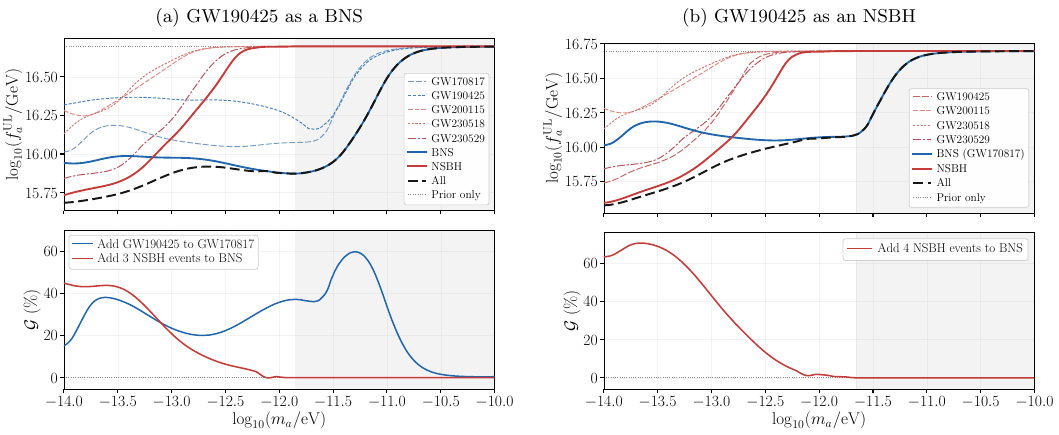}
    \caption{%
        Constraints on the axion decay constant $f_a$ with GW190425 treated as a BNS
        in (a) and as an NSBH in (b). We assume $Q_1Q_2>0$ for all BNSs. The upper
        panels show one-sided $3\sigma$ credible upper limits $f_a^{\mathrm{UL}}$ at
        fixed axion mass $m_a$. Thin curves show individual limits for BNSs (blue)
        and NSBHs (red). Thick solid curves give the combined limits for each
        class, with GW170817 as the sole BNS in (b). The black dashed curve shows
        the joint limit from all five events. The gray dotted line marks the
        corresponding quantile of the prior. In the gray regions, axion dipole
        radiation is kinematically forbidden throughout the analyzed frequency
        band of every NSBH. The lower panels show the percentage reduction
        $\mathcal{G}=100\%\left(1-f_{a,\mathrm{new}}^{\mathrm{UL}}/f_{a,\mathrm{ref}}^{\mathrm{UL}}\right)$
        relative to the upper limit before each addition. In (a), we add GW190425
        to GW170817 (solid blue) and then the three NSBHs to the two BNSs (red).
        In (b), all four NSBHs are added to GW170817 (red).
    }
    \label{fig:constraint}
\end{figure*}

\section{Data and joint inference}
\label{sec:DJ}
We analyze the BNS GW170817 and three NSBHs (GW200115, GW230518, and GW230529)\footnote{We exclude GW190814 because its $2.6\,M_\odot$ secondary may be a black hole~\cite{Essick:2020ghc,LIGOScientific:2020zkf}.}. For GW190425, we consider both classifications separately. We use the strain data, noise power spectral densities, and calibration uncertainty envelopes released by the LVK for each event~\cite{LIGOScientific:2026jgl}. The low-frequency cutoff $f_{\min}$ is $20\,\mathrm{Hz}$ for all events except GW170817, for which we adopt the $23\,\mathrm{Hz}$ lower limit of the GWTC-1 noise spectra~\cite{LIGOScientific:2018mvr}. Table~\ref{tab:event_limits} lists the inspiral cutoffs $f_{\max}=0.018c^3/(GM_{\mathrm{det}})$~\cite{Khan:2015jqa}, evaluated at a fixed reference value of the detector-frame total mass for each event. The strain data are sampled at the lowest power-of-two rate (in $\mathrm{Hz}$) whose Nyquist frequency exceeds $f_{\max}$.

We analyze each event separately using Bilby~2.8.0 \cite{Ashton:2018jfp} with Dynesty~3.0.0 \cite{Speagle:2019ivv}, 1000 live points, the acceptance-walk proposal with $\texttt{naccept}=60$. For BNSs, we place standard neutron star priors directly on the tidal deformabilities $\Lambda_1$ and $\Lambda_2$. In NSBHs, we set $\Lambda_1=0$ for the black hole primary. The axion mass $m_a$ and decay constant $f_a$ are shared across all events. We define $\lambda=(\bar{x},\bar{y})$, where $\bar{x}=\log_{10}(m_a/\eV)$ and $\bar{y}=\log_{10}(f_a/\GeV)$. Under the common prior $\pi(\lambda)$, $\bar{x}$ and $\bar{y}$ are independently and uniformly distributed over $[-14,-10]$ and $[15,16.7]$, respectively. The choice of these bounds is discussed in the \hyperref[app:axion]{Appendix}. For other parameters, we adopt the corresponding LVK priors.

For $N$ independent events with data $D=\{d_i\}_{i=1}^{N}$, the joint likelihood is the product of the individual likelihoods $\mathcal{L}_i^{\mathrm{marg}}$, each marginalized over the binary parameters of event $i$ with their respective priors. The joint posterior is therefore~\cite{Zimmerman:2019wzo,Perkins:2021mhb,Xie:2024xex}
\begin{equation}
    p(\lambda \mid D) = \frac{1}{Z_{\mathrm{joint}}} \pi(\lambda) \prod_{i=1}^{N} \mathcal{L}_i^{\mathrm{marg}}(\lambda),
\end{equation}
where $Z_{\mathrm{joint}}$ is the joint evidence.

By Bayes' theorem, $\mathcal{L}_i^{\mathrm{marg}}(\lambda)\propto p_i(\lambda\mid d_i)/\pi(\lambda)$, where $p_i$ is the marginal posterior for event $i$. The joint posterior can thus be expressed in terms of the individual posteriors as~\cite{DelPozzo:2013ala}
\begin{equation}
\label{eq:Joint}
    p(\lambda \mid D) = \frac{1}{\mathcal N}  \frac{\prod_{i=1}^{N} p_i(\lambda \mid d_i)}{[\pi(\lambda)]^{N-1}},
\end{equation}
where $\mathcal N$ is a normalization constant.

We project the posterior samples for each event onto the $(\bar{x},\bar{y})$ plane. The marginal posterior $p_i(\lambda\mid d_i)$ is then reconstructed using KDE in GetDist~\cite{Lewis:2019xzd}, with a first-order correction at the prior boundaries. We evaluate the resulting densities on a common grid and combine them according to Eq.~(\ref{eq:Joint}). For each classification of GW190425, we derive one-sided $3\sigma$ credible upper limits on $f_a$ at fixed $m_a$ from the BNS subset, the NSBH subset, and all five events combined.


\section{Results}
\label{sec:Results}
The upper panel of Fig.~\ref{fig:constraint}(a) compares the individual and combined upper limits on $f_a$ as functions of $m_a$, with GW190425 included in the BNS sample. As $m_a$ decreases, the upper limit from the two BNS events passes through a minimum and then rises slightly. For $ m_a \lesssim10^{-13}\eV$, the BNS upper limit varies little, whereas that from the three NSBH events continues to decrease. The joint upper limit from all five events reaches its minimum of $4.83 \times10^{15}\GeV $ at $m_a=10^{-14}\eV$. The lower panel of Fig.~\ref{fig:constraint}(a) shows the percentage reduction in the upper limit as additional events are included. Adding GW190425 to GW170817 yields the greatest improvement for $10^{-12}\eV \lesssim m_a\lesssim10^{-11}\eV$, whereas the subsequent inclusion of the three NSBH events is most effective for $m_a\lesssim10^{-13}\eV$. As shown in Fig.~\ref{fig:constraint}(b), treating GW190425 as an NSBH lowers the minimum joint upper limit to $3.77\times10^{15}\GeV$ at $m_a=10^{-14}\eV$. Relative to the BNS interpretation, the NSBH interpretation tightens the joint bound for $m_a \lesssim1.5\times10^{-13}\eV$ but weakens it between this mass and $10^{-11}\eV$.

The range of the axion force and the threshold for dipole radiation govern the overall trends in Fig.~\ref{fig:constraint}. During the observed inspiral of a BNS, the orbital separation $r$ decreases from several hundred to a few tens of kilometers. At $m_a=10^{-11}\eV$, the axion force has a range of only $\lambda_a=1/m_a\simeq19.7\,\mathrm{km}$ and is suppressed over most of the inspiral, limiting the accumulated phase shift. As $m_a$ decreases, the force becomes appreciable at progressively larger separations. By $m_a=10^{-13}\eV$, its range has grown to about $1970\,\mathrm{km}$, well beyond the largest separation probed. Further decreases in $m_a$ therefore have little effect on the phase shift due to the force. The BNS bound need not be tightest in this regime, since it also depends on dipole radiation, detector sensitivity, and parameter correlations.

In our NSBH waveforms, the axion correction to the GW phase arises solely from dipole radiation. At $m_a=10^{-12}\eV$, \mbox{Eq.~\eqref{eq:threshold}} gives $f_{\mathrm{th}}\simeq484\,\mathrm{Hz}$. Even when this threshold lies within the analyzed band, dipole radiation is confined to the late inspiral and its power is suppressed just above threshold. For some NSBHs, $f_{\mathrm{th}}$ already exceeds $f_{\max}$. In the gray regions of Fig.~\ref{fig:constraint}, $f_{\mathrm{th}}\geq f_{\max}$ for every NSBH in the sample. At $m_a=10^{-13}\eV$, the threshold falls to $48.4\,\mathrm{Hz}$, still within the analyzed band of every event. As $m_a$ decreases further, dipole radiation sets in earlier in both BNS and NSBH inspirals, and its power is less suppressed at a fixed GW frequency above threshold. In a BNS, however, the contributions of the two stars to the dipole nearly cancel when $Q_1/M_1\simeq Q_2/M_2$. The absence of this cancellation in NSBHs helps explain why their upper limits decrease by a larger fraction than the BNS limits as $m_a$ falls from $10^{-13}$ to $10^{-14}\,\mathrm{eV}$. 

The long-range axion force induces a degeneracy between $f_a$ and the chirp mass~\cite{Zhang:2021mks}. In a BNS, nearly equal ratios of axion charge to mass suppress dipole radiation, limiting its ability to break this degeneracy. At $m_a=10^{-14}\eV$, the GW170817 posterior exhibits a tail toward larger $f_a$ and smaller chirp masses. In the joint analysis, NSBHs independently constrain $f_a$ through dipole radiation, suppressing this tail (see Fig.~\ref{fig:degeneracy} in the \hyperref[app:axion]{Appendix}).

Fig.~\ref{fig:exclusion} compares our results with existing astrophysical and cosmological constraints. At $m_a=10^{-14}\eV$, the joint upper limits on $f_a$ are $4.83\times10^{15}\GeV$ and $3.77\times10^{15}\GeV$ for the BNS and NSBH interpretations of GW190425, respectively. Both lie below the published GW170817 bound of approximately $1.6\times10^{16}\GeV$~\cite{Zhang:2021mks}. We extrapolate our bounds to the massless limit by holding them fixed below $m_a=10^{-14}\eV$. Under either interpretation of GW190425, the joint GW exclusion overlaps the white dwarf exclusion~\cite{Balkin:2022qer} at low axion masses. While the two regions remain separated at higher masses, our analysis closes the gap in $f_a$ between the published GW170817 and white dwarf bounds for $m_a\lesssim2\times10^{-13}\eV$.

\section{Conclusions and discussion}
\label{sec:conclusion} 
BNS and NSBH inspirals provide complementary constraints on $f_a$. At higher $m_a$, the axion force can affect the late inspiral of a BNS even when the threshold for dipole radiation lies above the observed band. At low $m_a$, dipole radiation can turn on early in an NSBH inspiral, and the axion dipole moment is free of the partial cancellation that occurs in BNSs with similar charge-to-mass ratios. BNSs dominate the joint constraints at higher masses, whereas adding NSBHs substantially lowers the upper limit on $f_a$ for $m_a\lesssim 10^{-13}\eV$ despite their modest SNRs.

NSBHs provide an independent constraint on $f_a$ through dipole radiation. Moreover, this weakens the degeneracy that the long-range axion force induces between $f_a$ and the chirp mass of GW170817. The tighter bounds on $f_a$ reflect both the information accumulated across events and the different ways in which the axion parameters enter the GW phase in BNSs and NSBHs.

Within the adopted model for stellar axion charges, the five events jointly probe regions of parameter space that no single event excludes. At low axion masses, the GW exclusion extends to smaller values of $f_a$, closing the gap between the published GW170817 and white dwarf bounds. Binary orbital evolution and the white dwarf mass-radius relation provide independent tests of the mechanism by which dense matter sources a macroscopic axion field. 

As detector upgrades expand the LVK sample of BNS and NSBH inspirals, we expect tighter joint bounds on $f_a$ and a weaker degeneracy with the chirp mass.

\begin{acknowledgments}
This work was supported by the National Natural Science Foundation of China under grant number 12603066.
H.-T. Wang is also supported by the Natural Science Foundation of Liaoning Province (Doctoral Scientific Research Start-up Fund, Grant No. 2025-BS-0065) and the Fundamental Research Funds for the Central Universities at Dalian University of Technology.
J.~Z. is supported by the NSFC under Grant No.~E414660101. 
This research made use of data and software obtained from the Gravitational Wave Open Science Center, a service of LIGO Laboratory, the LIGO Scientific Collaboration, the Virgo Collaboration and KAGRA.
\end{acknowledgments}

\appendix*
\renewcommand{\appendixname}{APPENDIX}
\section{}
\label{app:axion}
\renewcommand{\theequation}{A\arabic{equation}}

\subsection{Orbital evolution}
Differentiating the Yukawa potential gives
\begin{equation}
\boldsymbol F_a=-\frac{Q_1Q_2}{4\pi r^2}(1+m_ar)e^{-m_ar}
\hat{\boldsymbol r}.
\end{equation}
For circular motion, the leading modified Kepler relation is
\begin{equation}
\Omega^2=\frac{GM}{r^3}
\left[1+\beta(1+m_ar)e^{-m_ar}\right],
\label{eq:kepler}
\end{equation}
where $\beta=Q_1Q_2/(4\pi GM_1M_2)$. The total orbital energy includes the kinetic-energy change induced by this relation; it is not obtained by simply adding $V_a$ to the GR energy at fixed frequency. At fixed separation it is
\begin{equation}
E(r)=-\frac{GM_1M_2}{2r}
+\frac{Q_1Q_2}{8\pi r}(m_ar-1)e^{-m_ar}.
\label{eq:orbitalenergy}
\end{equation}
The leading tensor-wave luminosity is $P_{\rm GR}=32G\mu^2r^4\Omega^6/5$, where $\mu=M_1M_2/M$. Both $E$ and $P_{\rm GR}$ must be expanded at fixed $f=\Omega/\pi$ using Eq.~(\ref{eq:kepler}), before adding the axion luminosity in Eq.~(\ref{eq:power}).

Energy balance, $\dot E=-P$, gives the stationary-phase relation
\begin{equation}
\frac{d^2\Psi}{df^2}
=2\pi\frac{dt}{df}
=-\frac{2\pi}{P(f)}\frac{dE(f)}{df}.
\label{eq:phasebalance}
\end{equation}
The integration constants are absorbed into the coalescence time and phase. We write
\begin{equation}
\widetilde h(f)=H_{\rm GR}(f)
\exp[-i(\Psi_{\rm GR}(f)+\Psi_a(f))],
\end{equation}
retaining the leading terms quadratic in the charges and neglecting $\mathcal O(Q^4)$ and post-Newtonian corrections of order $\mathcal O(Q^2v^2)$~\cite{Huang:2018pbu,Zhang:2021mks}. No induced-charge contribution is included.

\subsection{Closed-form phase}
Define $x=\pi GMf$, $\alpha=GMm_a$, $\eta=M_1M_2/M^2$, and
\begin{equation}
\delta q=\frac{1}{4\sqrt{2\pi G}}
\left(\frac{Q_1}{M_1}-\frac{Q_2}{M_2}\right).
\end{equation}
The leading phase is~\cite{Zhang:2021mks}
\begin{equation}
\Psi_a=\Psi_a^E+
\begin{cases}
\Psi_a^{P>},&x>\alpha,\\
\Psi_a^{P<},&x\leq\alpha.
\end{cases}
\label{eq:phasepieces}
\end{equation}
The expressions below retain the phase convention of that calculation. They are defined up to a constant and a term linear in $f$.

\begin{figure*}[!t]
    \centering
    \includegraphics[width=\textwidth]{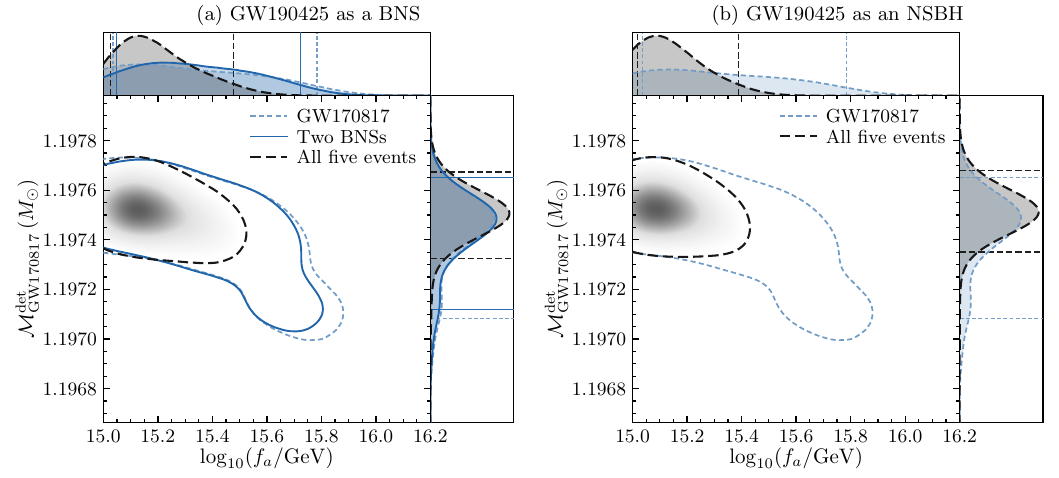}
    \caption{
        Joint posteriors for $\log_{10}(f_a/\GeV)$ and the detector-frame chirp mass of GW170817 at $m_a=10^{-14}\,\mathrm{eV}$. GW190425 is treated as a BNS in (a) and as an NSBH in (b). Dashed contours show the 90\% credible regions for GW170817 alone (light blue) and all five events (black). The solid blue contour in (a) shows the corresponding region for the two BNS events. Gray shading indicates the joint posterior density for all five events. The top and right panels show the marginal posteriors. The vertical and horizontal lines mark the corresponding interval bounds.
    }
    \label{fig:degeneracy}
\end{figure*}

\begin{widetext}
\begin{align}
\Psi_a^E={}&
\frac{5}{64}\frac{\beta e^{-\alpha/x^{2/3}}}{\eta x^{5/3}}
\left[
-4-\frac{32x^{2/3}}{\alpha}-\frac{138x^{4/3}}{\alpha^2}
-\frac{360x^2}{\alpha^3}
+\frac{360x^{8/3}(e^{\alpha/x^{2/3}}-1)}{\alpha^4}
-\frac{21\sqrt{\pi}x^{5/3}e^{\alpha/x^{2/3}}
\operatorname{Erf}(\alpha^{1/2}/x^{1/3})}{\alpha^{5/2}}
\right],
\label{eq:psiE}\\
\Psi_a^{P>}={}&
\frac{5}{254951424}\frac{\delta q^2}{\eta x^{16/3}}
\bigg[
-\sqrt{x^2-\alpha^2}
\left(-822640\alpha^2+\frac{227089x^6}{\alpha^4}
+\frac{261342x^4}{\alpha^2}+671304x^2\right)
\nonumber\\
&+\frac{140049x^7}{\alpha^4}
{}_2F_1\left(-\frac56,\frac12;\frac16;\frac{\alpha^2}{x^2}\right)
+320x\left(1183\alpha^2+\frac{512x^6}{\alpha^4}
-\frac{684x^4}{\alpha^2}-741x^2\right)
{}_2F_1\left(-\frac12,-\frac13;\frac23;\frac{\alpha^2}{x^2}\right)
\nonumber\\
&+960x\left(-1183\alpha^2-\frac{80x^6}{\alpha^4}
+\frac{684x^4}{\alpha^2}+741x^2\right)
{}_2F_1\left(-\frac13,\frac12;\frac23;\frac{\alpha^2}{x^2}\right)
\bigg],
\label{eq:psiPabove}\\
\Psi_a^{P<}={}&
\frac{25\sqrt{\pi}}{1536}
\frac{\delta q^2}{\alpha^{10/3}\eta}
\frac{\Gamma(5/3)\Gamma(11/3)x-\Gamma(7/6)\Gamma(25/6)\alpha}
{\Gamma(11/3)\Gamma(25/6)}.
\label{eq:psiPbelow}
\end{align}
\end{widetext}

Here $\operatorname{Erf}$, ${}_2F_1$, and $\Gamma$ are the error, hypergeometric, and gamma functions. Equation~(\ref{eq:psiPbelow}) is affine in $f$, consistent with the absence of radiation below threshold. If the threshold is above the entire observed band of an NSBH event, this contribution is degenerate with the coalescence time and phase; it does not supply an intrinsic waveform constraint.

The inverse powers of $\alpha$ in Eqs.~(\ref{eq:psiE}) and~(\ref{eq:psiPabove}) cancel in their long-range limits. Stable numerical evaluation therefore requires care at small $\alpha$, rather than separate low-precision evaluation of the displayed terms. The approximation also assumes that the charge-induced changes to the orbit remain perturbative; charge formation alone does not establish this condition.

\Needspace{6\baselineskip}
\subsection{Axion prior bounds}
The prior on $m_a$ spans the mass ranges probed through the axion force and dipole radiation during inspiral. The upper prior bound $f_a\simeq5\times10^{16}\,\mathrm{GeV}$ lies near the estimated threshold for axion sourcing by a typical neutron star at $m_a=10^{-10}\,\mathrm{eV}$.
We set the lower bound at $f_a=10^{15}\,\mathrm{GeV}$, for which the waveforms are difficult to distinguish from their GR counterparts at the observed SNRs. In the low mass limit, the corresponding phase shifts are roughly two orders of magnitude smaller than those implied by the GW170817 limit on $f_a$~\cite{Zhang:2021mks} and the GW230529 limit on the $-1$PN dipole phase coefficient~\cite{Sanger:2024axs}. This leaves ample room for the joint analysis to probe smaller deviations from GR.

\subsection{The degeneracy between \texorpdfstring{$f_a$}{fa} and the chirp mass}
At $m_a=10^{-14}\,\mathrm{eV}$, $m_a r\ll 1$ throughout the observed inspiral of GW170817. The Newtonian phase, including the leading force correction from Eq.~(\ref{eq:psiE}), is 
\begin{equation}
    \Psi_{\mathrm N}^{\mathrm{GR}}+\Psi_a^E \simeq \frac{3}{128}(\pi G\mathcal M_* f)^{-5/3} \left(1-\frac{2}{3}\beta\right),
\end{equation}
where $\mathcal M_*$ is the chirp mass of GW170817 in the detector frame. On the attractive branch, $\beta$ grows as $f_a^2$ at fixed stellar masses and radii. A smaller $\mathcal M_*$ can therefore compensate for a larger $f_a$~\cite{Zhang:2021mks} (see Refs.~\cite{Kopp:2018jom,Alexander:2018qzg}
for analogous degeneracies with other long-range forces).

For $f\gg f_{\mathrm{th}}$, the dipole term in Eq.~(\ref{eq:psiPabove}) scales as $f^{-7/3}$ and cannot be absorbed into a shift in chirp mass. In a BNS, the dipole contributions nearly cancel for $Q_1/M_1\simeq Q_2/M_2$. In an NSBH, $Q_{\rm BH}=0$ removes the leading Yukawa force and prevents dipole cancellation~\cite{Diedrichs:2023foj,Owen:2025odr,Huang:2018pbu}.

All events share $f_a$, and only the GW170817 waveform depends on $\mathcal M_*$. At fixed $m_a$, marginalizing over all binary parameters except $\mathcal M_*$ gives
\begin{equation}
    p(\bar y,\mathcal M_*\mid D) \propto p(\bar y,\mathcal M_*\mid d_*) \prod_{i\ne *} \mathcal L_i^{\mathrm{marg}}(\lambda),
\end{equation}
where $d_*$ denotes the GW170817 data. The product reweights the GW170817 posterior samples solely through $f_a$, leaving the conditional distribution of $\mathcal M_*$ at each $f_a$ unchanged. The NSBH data disfavor large $f_a$ and thereby suppress solutions in which a smaller $\mathcal M_*$ compensates for a stronger axion force.

In Fig.~\ref{fig:degeneracy}(a), adding GW190425 as a BNS leaves the $90\%$ credible contour for GW170817 nearly unchanged. The three NSBHs markedly shorten its extension toward larger $f_a$ and smaller $\mathcal M_*$. This contraction is more pronounced in Fig.~\ref{fig:degeneracy}(b), where GW190425 is treated as an NSBH.

\bibliography{ref}

\end{document}